\documentclass[conference]{IEEEtran}

\usepackage[utf8]{inputenc}
\usepackage[T1]{fontenc}        
\usepackage{amsmath,amssymb,amsfonts}
\usepackage{graphicx}
\usepackage{textcomp}
\usepackage{xcolor}
\usepackage{float}
\usepackage{tikz}
\usepackage{pgfplots}
\pgfplotsset{compat=newest}
\usetikzlibrary{positioning, shapes.geometric, arrows.meta, fit}
\usepackage{subcaption}
\usepackage{array,tabularx,booktabs}
\usepackage{siunitx}
\usepackage{ragged2e}
\usepackage{etoolbox}
\usepackage{enumitem}
\usepackage{makecell}
\usepackage{multirow}
\usepackage{pifont}
\usepackage{listings}
\usepackage{comment}
\usepackage{url}
\usepackage{balance}
\usepackage{algorithm}
\usepackage{algorithmic}
\usepackage{xurl}
\IEEEoverridecommandlockouts
\usepackage{hyperref}
\usepackage{eso-pic}

\newcolumntype{Y}{>{\RaggedRight\arraybackslash}X}
\setlist[itemize]{noitemsep, topsep=2pt}

\definecolor{codegreen}{rgb}{0,0.6,0}
\definecolor{codegray}{rgb}{0.5,0.5,0.5}
\definecolor{codepurple}{rgb}{0.58,0,0.82}
\definecolor{backcolour}{rgb}{0.95,0.95,0.92}

\lstdefinestyle{mystyle}{
    backgroundcolor=\color{backcolour},
    commentstyle=\color{codegreen},
    keywordstyle=\color{magenta},
    numberstyle=\tiny\color{codegray},
    stringstyle=\color{codepurple},
    basicstyle=\ttfamily\footnotesize,
    breakatwhitespace=false,
    breaklines=true,
    captionpos=b,
    keepspaces=true,
    numbers=left,
    numbersep=5pt,
    showspaces=false,
    showstringspaces=false,
    showtabs=false,
    tabsize=2
}
\lstdefinelanguage{TLA}{
  keywords={VARIABLES,Init,Next,UNCHANGED},
  morekeywords=[2]{DDMR26},
  sensitive=true,
  morecomment=[l]{\\*},
  morestring=[b]"
}

\begin{document}
\AddToShipoutPictureBG*{%
  \AtPageUpperLeft{%
    \put(\LenToUnit{\dimexpr(\paperwidth-\textwidth)/2\relax},\LenToUnit{-0.60in}){%
      \parbox[b]{\textwidth}{\centering\scriptsize
        Accepted manuscript of: T. Lu, 2026 Int.\ Conf.\ on Emerging Trends in Engineering and Computing (ETECOM), Paris, France, pp.~1045--1050, DOI: 10.1109/ETECOM71863.2026.11811287.\\
        \copyright~2026 IEEE. Personal use of this material is permitted. Permission from IEEE must be obtained for all other uses, in any current or future media, including reprinting/republishing this material for advertising or promotional purposes, creating new collective works, for resale or redistribution to servers or lists, or reuse of any copyrighted component of this work in other works.}}}}

\title{Verifier-Guided Repair of LLM-Generated TLA+ Specifications: A Skill-Mediated Agentic Loop for NASA DDMR-26}

\author{
\IEEEauthorblockN{Tianxiang Lu}
\IEEEauthorblockA{
IU International University of Applied Sciences, Juri-Gagarin-Ring 152, 99084 Erfurt, Germany \\
Email: tianxiang.lu@iu.org \quad ORCID: \href{https://orcid.org/0009-0006-4462-1636}{0009-0006-4462-1636}
}
}
\maketitle
\begin{abstract}
Large language models (LLMs) can draft formal specifications from natural-language requirements, but a draft is useful only if a model checker can execute it and its encoded properties hold. We evaluate a bounded, verifier-guided workflow for LLM-generated TLA+ specifications: TLC verification gates repair; failing specifications are regenerated once using TLC diagnostics and a matching reusable repair skill; passing specifications bypass repair. On 100 paired trials for NASA requirement DDMR-26 with GPT-4o, TLC accepts and explores 20/100 initial and 88/100 final specifications (\emph{executable pass}; 68 of 80 failing trials rescued). The pipeline's generated TLC configurations omitted the encoded invariants in 87 of the 88 passing runs; re-checking all passing specifications against \texttt{TypeOK} and \texttt{DDMR26} gives 19/100 initial and 75/100 final passes (\emph{property pass}; 56 of 80 rescued). Repairability depends on failure class: unknown-operator failures were rescued in 40/45 trials and missing next-state assignments in 27/27 (21/27 under property pass), whereas IF/THEN/ELSE parse errors (0/4) and Boolean-evaluation errors (0/3) were never rescued. The study is a pilot: one requirement, one LLM, one repair attempt, a persistent order-dependent skill registry, and no no-skill control, so it does not isolate the contribution of skills or of human-approved skill synthesis.
\end{abstract}


\section{Introduction}

Trustworthy AI engineering requires more than generating plausible software artifacts: AI-generated artifacts must also be amenable to machine-checkable assurance. This is particularly important for safety- and security-critical systems, where testing and inspection alone may provide insufficient evidence of correctness. Formal specification addresses this need by expressing system behavior mathematically and enabling executable verification. Its practical relevance is well established; for example, AWS has used TLA+ and model checking to reason about complex distributed systems including S3, DynamoDB, and EBS~\cite{Newcombe2015}.

Large language models (LLMs) offer an opportunity to reduce the effort of constructing formal artifacts from natural-language requirements. However, generation alone does not establish that a specification is executable or correct.

This motivates a broader engineering paradigm in which the LLM and verifier operate in a feedback loop: the LLM generates a formal artifact, executable verification provides machine-checkable evidence, and the LLM uses that evidence to produce a revised candidate.

We use two explicitly weak criteria. \emph{Executable pass} (EP): TLC accepts the module and completes exploration under the configuration generated by the pipeline. \emph{Property pass} (PP): an EP-passing module additionally satisfies \texttt{TypeOK} and \texttt{DDMR26} as defined in the module, checked under a fixed configuration (Sec.~\ref{sec:rescoring}). Neither establishes semantic faithfulness to the natural-language requirement. ``Agentic'' here means bounded, tool-mediated iteration without policy learning.

We investigate this paradigm through a replayable verifier-in-the-loop workflow coupling LLM-based TLA+ generation with TLC model checking, reusable repair skills, a single bounded repair attempt, and an architecture for human-approved skill synthesis. The workflow is evaluated on NASA requirement DDMR-26 for the Capture Latch Assembly of the NASA Docking System~\cite{Dick2018CaptureLatch}. A strictly paired experiment of $N=100$ trials compares each initial specification with the outcome obtained after conditional verifier-guided repair.

The experimental design is deliberately conditional: an initially successful specification does not enter the repair loop, whereas an initially failing specification receives one repair attempt. For previously unrecognized failure patterns, the LLM proposes a repair skill and a human must explicitly accept or reject the proposal; rejection feedback is incorporated into the subsequent proposal. This design separates routine repair from human-governed synthesis of new repair knowledge. In this run every first diagnostic matched an existing skill, so synthesis is not evaluated (Sec.~\ref{sec:failure}).

The main contributions are:
\begin{itemize}
\item \textbf{Skill-mediated verifier-guided repair.}
A bounded workflow that gates repair using TLC, applies reusable skills to recognized failures, and supports human-approved skill synthesis for previously unrecognized failures (architecture; not evaluated here).

\item \textbf{Paired evaluation under two criteria.} 100 identical initial specifications scored by EP (20 $\rightarrow$ 88) and PP (19 $\rightarrow$ 75), including an independent re-verification that exposed a silent invariant drop in the generated TLC configurations; the re-scoring script is released.

\item \textbf{Failure-class analysis.} Trial-level rescue by matched skill, showing heterogeneous repairability and 12 EP rescues that violate the encoded property.

\end{itemize}

Specifications, configurations, prompt templates, available TLC logs, metadata, the re-scoring script and per-trial re-scoring results are released\footnote{\url{https://doi.org/10.5281/zenodo.23287697}}.
\section{Related Work}
\label{sec:related_work}

\textbf{LLMs and formal methods.}
Recent work has explored LLM-based translation from natural language into executable formal representations, including NL2SMT~\cite{S095058492600218120261001}, Natural2CTL~\cite{S016412122600174320261001}, and NL2ACSL~\cite{S095070512502211720260228}. These approaches demonstrate the potential of neural generation for formalization while consistently exposing a gap between syntactic validity and executable semantic correctness.

\textbf{Verification-guided generation and repair.}
A complementary research direction uses model checking, symbolic execution, or other executable feedback to guide LLM generation and repair. TRACE~\cite{S095058492600047920260501}, Preguss~\cite{edscma_379826820260410}, ESBMC-AI~\cite{edseee_1108172720250428}, and Trusta~\cite{S016764232500027920250901} demonstrate verifier- or execution-guided synthesis and repair, while neural-symbolic approaches~\cite{18247553520250115,LeCong2025ProgramSemantics} couple neural generation with symbolic reasoning. Agentic software-engineering systems such as SWE-agent~\cite{Yang2024SWEagent}, OpenHands~\cite{Wang2025OpenHands}, Self-Refine~\cite{Madaan2023SelfRefine}, Reflexion~\cite{Shinn2023Reflexion}, Blueprint2Code~\cite{4118082120251017}, and SEIDR~\cite{edscma_3719351} similarly demonstrate the value of iterative tool-mediated repair. However, these approaches primarily address programs or general software artifacts rather than controlled repair of executable TLA+ specifications.

\textbf{LLM-based TLA+ generation.}
In prior work, Lu~\cite{lu2026smartnets} coupled LLM-generated TLA+ invariants with TLC-based model checking in a neural-symbolic workflow, demonstrating the value of executable verification for exposing latent assumptions and producing traceable counterexamples. That work focused on LLM-assisted invariant generation for a specific verification task rather than natural-language-to-TLA+ specification synthesis or iterative verifier-guided repair. Subsequent work substantially broadened the study of LLM-based TLA+ generation: Bisharat et al.~\cite{Bisharat2026LLMTLA} systematically evaluated 30 LLMs across 205 specifications, while TLA+-Bench~\cite{Bisharat2026TLABench} emphasized execution-grounded evaluation and benchmark configuration. Spencer et al.~\cite{Spencer2026TLAProver} further use TLC as a reward signal for preference optimization and repair. More recently, the concurrently developed push-button agentic tool Specula~\cite{cheng2026specula} was reported to find 249 bugs across 48 open-source system projects.

\textbf{Trustworthiness approaches.}
Established trustworthy-AI approaches address different assurance mechanisms:
SHAP and LIME provide post-hoc explanations of model predictions
~\cite{Lundberg2017SHAP,Ribeiro2016LIME}, while ontology- and
knowledge-graph-based methods encode structured domain knowledge and
relationships~\cite{Hogan2021KnowledgeGraphs}, and neuro-symbolic methods
combine neural learning with symbolic representations or reasoning
~\cite{Zhou2022NeuroSymbolic}. In contrast, this work targets the generated
formal artifact itself: TLC provides executable verification feedback that
drives bounded repair of LLM-generated TLA+ specifications.

This motivates the following central research question:
\begin{quote}
\textbf{RQ:} To what extent does verifier-guided repair rescue initially
failing LLM-generated TLA+ specifications?
\end{quote}
We address this question through a strictly paired baseline/repair experiment,
complemented by a trial-level failure-class analysis.

\section{NASA DDMR-26 Case Study and Motivation}
\subsection{Requirement Context}

This study uses NASA requirement DDMR-26~\cite{Dick2018CaptureLatch} as a representative
safety-critical space-system requirement for investigating executable
formal specification engineering. DDMR-26 mandates direct indication of
the critical states of each mechanism. We focus on the Capture Latch
Assembly (CLA), a subsystem of the NASA Docking System (NDS) responsible
for establishing and maintaining the mechanical connection during
docking. The CLA comprises a motor, latch pawl, secondary release
mechanism, and passive striker.

\begin{figure}[htbp]
    \centering
    \includegraphics[width=\linewidth]{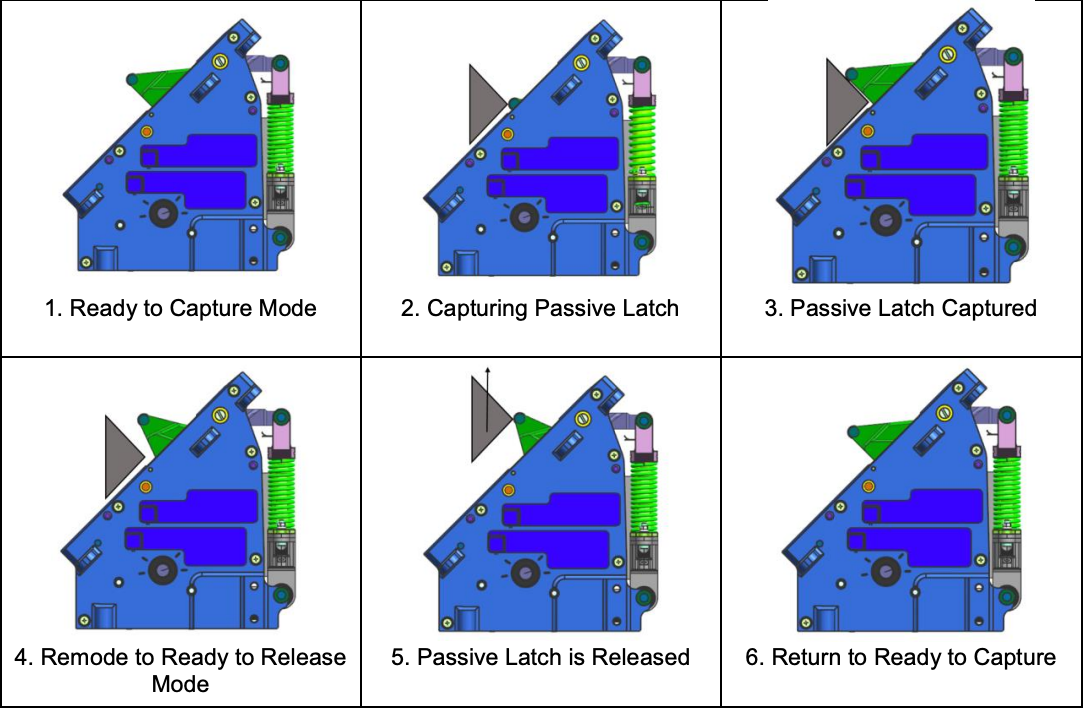}
    \caption{Nominal capture and release sequence of the CLA \cite{Dick2018CaptureLatch}.}
    \label{fig:cla-sequence}
\end{figure}

The nominal CLA operation proceeds from ready-to-capture through pawl
engagement, motor repositioning, release, and return to the ready state,
as illustrated in Figure~\ref{fig:cla-sequence}.

For the CLA, direct indication is achieved by measuring the position of
the latch pawl itself, whereas indirect indication, such as drivetrain
position, may become unreliable under mechanical failures or backlash.
DDMR-26 therefore motivates modeling the mechanism's observable state
explicitly rather than relying solely on proxy variables, making it a
particularly suitable case for executable specification and verification.

\subsection{TLA+ Model and Executable Verification}

The CLA is modeled using state variables, an explicit initial predicate,
a composite transition relation, and the DDMR-26 invariant.
The following excerpt, taken from the expert reference model, shows the core constructs of the executable model. The LLM-generated modules instead index state over \texttt{1..N} (\texttt{CONSTANT N}, set to $K=3$) and define their own \texttt{TypeOK} and \texttt{DDMR26}.

\begin{lstlisting}[language=TLA]
------------ MODULE CLA --------------
EXTENDS Integers
VARIABLES motor,striker,latch,nea,motorPosition,updatePhase
Init ==
    /\ motor = "stopped"
    /\ striker = FALSE
    ...
    /\ updatePhase = "none"

MotorDrive ==
    /\ updatePhase = "none"
    /\ motor = "stopped"
    /\ motor' = "driving"
    /\ updatePhase' = "motorPositionUpdate"
    /\ UNCHANGED <<striker, latch, nea, motorPosition>>
...
vars == <<motor,striker,latch,nea,motorPosition,updatePhase>>
Next ==
    \/ MotorDrive \/ MotorStop ... \/ NeaFire
Spec == Init /\ [][Next]_vars
TypeOK ==
    /\ motor \in {"driving", "stopped", "failed"}
    /\ striker \in BOOLEAN
    ...
    /\ updatePhase \in {"none",
    "motorPositionUpdate", "latchUpdate"}
DDMR26 == updatePhase="none" => latch=motorPosition
\end{lstlisting}
The model defines the initial state, transition relation, type invariant, and DDMR-26 invariant. The configuration below is the one used for PP checking of the generated modules; the pipeline's own generated configurations differ.

\begin{lstlisting}
CONSTANT N = 3
SPECIFICATION Spec
INVARIANTS
    TypeOK
    DDMR26
CHECK_DEADLOCK FALSE
\end{lstlisting}
 The reference \texttt{DDMR26} relates the latch position to the recorded motor position; it is a state-consistency proxy for direct indication, not direct indication itself. The LLM-generated variants differ (e.g., relating mode to pawl position).

\section{Verifier-in-the-Loop Method}
\subsection{Architecture Overview}
\begin{figure}[ht]
    \centering
    \includegraphics[width=1\linewidth]{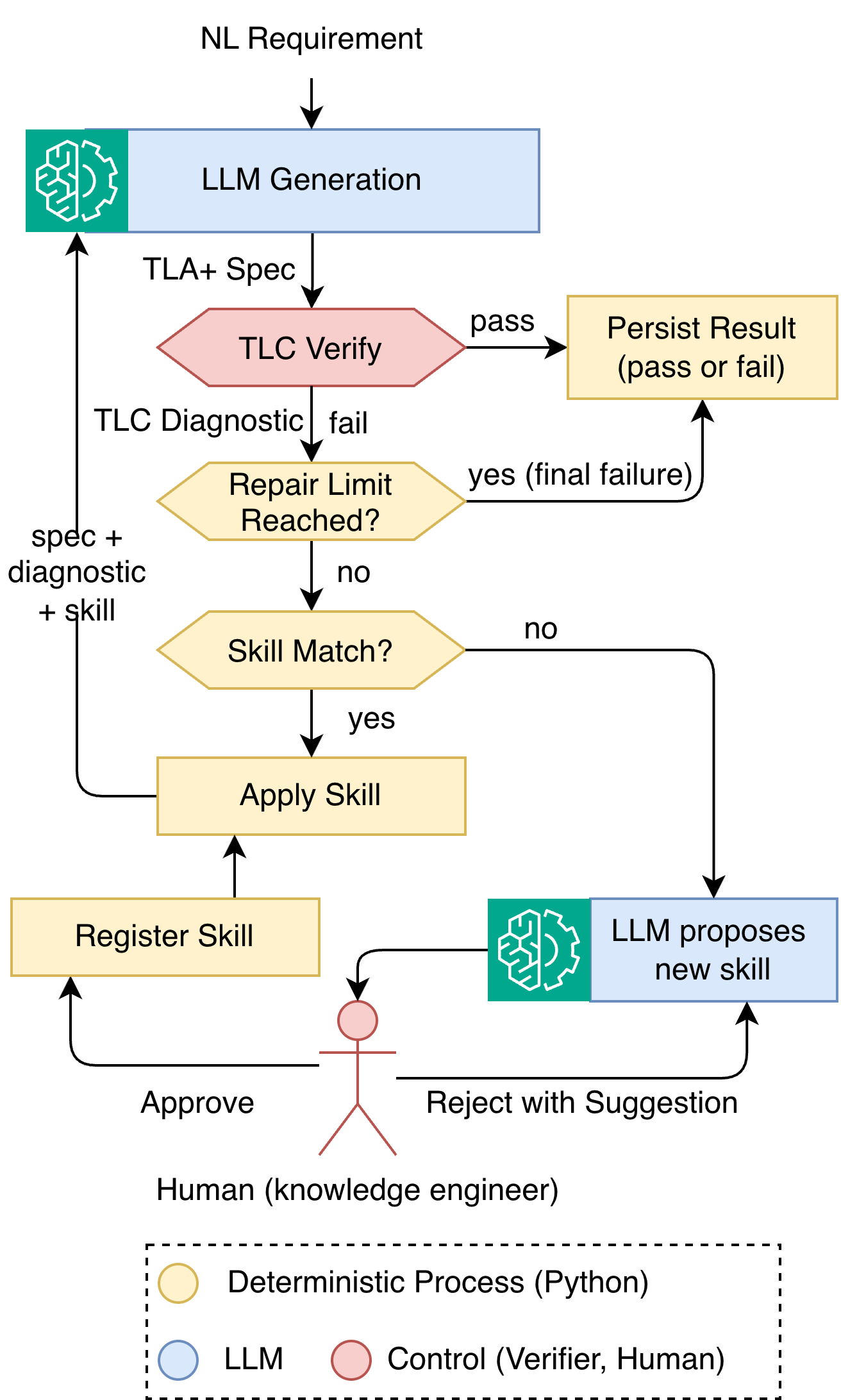}
    \caption{Verifier-in-the-loop architecture (red: control; blue: LLM; yellow: deterministic Python). A TLC failure within the repair limit is matched against the skill registry; a matched skill guides the next LLM attempt, an unmatched failure triggers an LLM skill proposal that a human approves (added to the registry at approval, whether or not the repair succeeds) or rejects with a suggestion. Number of allowed maximal attempts controls the call to LLM and are configurable.}
    \label{fig:verifier-loop-architecture}
\end{figure}

Figure~\ref{fig:verifier-loop-architecture} presents the core architecture of our verifier-in-the-loop experimentation platform, designed for replayable, stepwise analysis.

Each trial first generates and verifies an initial TLA+ specification. TLC acts as a gate: passing specifications terminate unchanged, while failing specifications enter repair. Recognized diagnostics invoke matching registry skills; unrecognized diagnostics trigger an LLM-generated skill proposal requiring explicit human approval. An approved skill is added to the registry at approval, so that it can be applied immediately and is available to later trials. Each trial has at most two attempts: the initial generation and one repair attempt ($\texttt{max\_iterations}=2$ counts the LLM generation).

\subsection{Verification Gate}
\label{sec:gate}
The pipeline builds the TLC configuration from each generated module and emits an \texttt{INVARIANTS} section only for definitions that pass a syntactic filter rejecting bodies containing brackets, angle brackets or tildes. Because the generated modules index state over \texttt{1..N}, this removed both properties in 87 of the 88 passing runs (one retained \texttt{TypeOK} only). EP therefore does not imply that \texttt{TypeOK} or \texttt{DDMR26} was checked.
Both arms also apply deterministic text normalizations to every generated module before verification (collapsing doubled primes and rewriting \texttt{\textbackslash subseteq} quantifier bounds).

\subsection{Transparency and Human-in-the-Loop Experiment Management}
\label{sec:hitl}
Human intervention is designed to occur only when no registry skill matches the diagnostic. The LLM then proposes a repair skill from the specification and TLC feedback, and the human approves it or rejects it with a suggestion that is incorporated into the next proposal; no model-parameter update or autonomous policy optimization is performed. Approval is an interactive console decision. Decisions are not written to the released artifacts, so proposals, approvals and rejections cannot be recovered for this run, and the registry is not reset between trials to allow the system to evolve over time, which makes trials order-dependent. In all 80 repair trials the first diagnostic matched a key present in the final registry (Sec.~\ref{sec:failure}), and the artifacts do not record whether any skill was synthesized during the run. Skill synthesis and human approval are therefore part of the architecture, not of the evidence.

\subsection{Experimental Configuration}
Table~\ref{tab:experiment_params} summarizes the experimental configuration.
Crucially, baseline and loop conditions use the \emph{identical initial
LLM-generated specification} for each trial; only subsequent verifier-guided
repair differs.
The replay provider validates this pairing by direct artifact comparison.
Modules and configurations of all attempts are persisted and the prompt templates are in the repository; rendered per-trial prompts, LLM sampling seeds and approval decisions were not stored, and TLC logs exist for failing attempts only, so passing attempts can be audited only by re-running TLC on the saved modules (Sec.~\ref{sec:rescoring}).

\begin{table}[htbp]
\caption{Experimental Configuration for the NASA DDMR-26 Case Study}
\label{tab:experiment_params}
\centering
\renewcommand{\arraystretch}{1.05}
\begin{tabularx}{\linewidth}{@{}lX@{}}
\toprule
\textbf{Parameter} & \textbf{Configuration} \\
\midrule
LLM & GPT-4o via enterprise shared API (Aug.\ 2026), temperature $0$, top-$p=1$; snapshot id not recorded \\
TLC & official \texttt{tla2tools} release, build 2026.05.26 (rev.\ 4ba7d88) \\
Trials & $N=100$ strictly paired baseline/repair trials \\
Generation & Domain-engineered TLA+ module scaffold with requirement-specific LLM-generated content; \texttt{.cfg} generated by the pipeline from the module \\
Baseline & One-shot generation followed by TLC verification \\
Repair & Conditional repair only for initially failing specifications \\
Attempts per trial & 2 (initial + one repair) \\
Repair knowledge & 17-skill registry at end of run, persistent across trials; skills enter on approval; approval interactive, not logged \\
Unknown failures & Architecture: LLM-generated skill proposal followed by mandatory human approval (not exercised in this run, Sec.~\ref{sec:failure})  \\
Verification & TLC exploration, deadlock off; invariants only if emitted by the generated cfg (EP); re-checked with \texttt{TypeOK}, \texttt{DDMR26} (PP) \\
Model size & $K=3$ instances (\texttt{CONSTANT N} in the modules) \\
Pairing & Identical initial specification used for baseline and corresponding repair trial \\
\bottomrule
\end{tabularx}
\end{table}

Although temperature was fixed at 0 and top-$p=1$, API calls were not assumed to be deterministic; each invocation was treated as a stochastic trial. Generation metadata and artifacts were recorded for each trial. The paired design compares identical initial artifacts across baseline and repair conditions.

Here, EP and PP are as defined in the Introduction; neither establishes requirement-level or physical-system fidelity. The model uses $K=3$ concurrently modeled CLA instances to expose interleavings under exhaustive finite-state exploration; under the released configurations 84 of the 88 passing modules have only 8 distinct reachable states, so exploration is exhaustive but small. This modeling pattern follows our standard TLA+ treatment of event-driven distributed systems~\cite{lu2026smartnets}, where bounded replication is intended to expose concurrency and interaction defects.

\begin{table}[htbp]
\caption{Division of Scaffolded and LLM-Generated Model Content}
\label{tab:scaffold}
\centering
\begin{tabularx}{\columnwidth}{@{}lX@{}}
\toprule
\textbf{Component} & \textbf{Source} \\
\midrule
TLA+ module structure & Fixed scaffold \\
TLC configuration & Generated by the pipeline from the module (Sec.~\ref{sec:gate}) \\
State variables & LLM-generated \\
Initial predicate & LLM-generated \\
Transition actions & LLM-generated \\
Requirement-specific invariant & LLM-generated \\
Variable domains / TypeOK instantiation & LLM-generated \\
\bottomrule
\end{tabularx}
\end{table}
Repair skills are scoped to a single error type or root cause per attempt to ensure a modular skill set, and both the LLM and the human are shown the policy stating this constraint. 

Repair is conditional on baseline verification. An initially passing specification
terminates without entering the repair loop, whereas an initially failing
specification is passed to the bounded repair process. Thus, the repair
condition does not modify initially successful baseline artifacts in the
reported experiment.

\subsection{Metrics and Statistical Precision}
\label{subsec:metrics}
The primary outcomes are EP and PP. We report initial verification success rate (ISR), final verification success rate (FSR), and conditional repair success rate (CRSR) where $c\in\{\mathrm{EP},\mathrm{PP}\}$:
\[
\begin{aligned}
\mathrm{ISR}_c=\tfrac{n^{c}_{\text{initial}}}{N},\quad
\mathrm{FSR}_c=\tfrac{n^{c}_{\text{final}}}{N},\quad
\mathrm{CRSR}_c=\tfrac{n^{c}_{\text{rescued}}}{n_{\text{entered repair}}}
\end{aligned}
\]
Since the repair gate is EP, $n_{\text{entered repair}}=80$ for both criteria; failure classes are reported per trial by first matched skill (Sec.~\ref{sec:failure}).

Outcomes are reported as counts and proportions. Because the skill registry persists across trials, trials are order-dependent and not independent; we report no significance test or confidence interval. Regression is excluded by construction, so a paired test on the structural zero cell would be uninformative.

\section{Results and Discussion}
\subsection{Overall Repair Effectiveness}
\label{sec:rescoring}

\begin{table}[htbp]
\caption{Outcomes by criterion ($N=100$; 80 trials entered repair;  Initial + Rescued = Final)}
  \label{tab:paired_n100}
  \centering
    \begin{tabular}{lrrrrr}
    \toprule
    Criterion & Initial & Rescued & Final & CRSR \\
    \midrule
    EP & 20 & 68 & 88 & 85.0\% \\
    PP & 19 & 56 & 75 & 70.0\% \\
    \bottomrule
    \end{tabular}
\end{table}

Of the 100 paired trials, 20 passed EP initially and 80 failed. As Table~\ref{tab:paired_n100} shows, conditional repair rescued 68 of the 80 failing trials, yielding 88 final EP passes and a CRSR of 85.0\%. The 20 initially passing trials bypassed repair by design and were therefore preserved.

PP values re-verify the saved final modules with TLC under \texttt{SPECIFICATION Spec}, \texttt{INVARIANTS TypeOK DDMR26}, \texttt{CHECK\_DEADLOCK FALSE} and \texttt{CONSTANT N = 3}; they are a re-scoring of saved modules, not a re-run of the loop. Trial~94 passes EP at baseline, never enters repair, and violates \texttt{DDMR26}; 12 of the 68 EP rescues also violate it (\texttt{TypeOK} is never violated). The loop did not observe these violations. In trial~8, for example, the repaired module's \texttt{ReadyToCapture} action latches the pawl while \texttt{mode} remains \texttt{"RTC"}, contradicting its own \texttt{DDMR26} after two steps. A violation can indicate a faulty specification or a faulty LLM-generated invariant; the workflow cannot distinguish them.

\subsection{Failure Analysis and Skill Registry}
\label{sec:failure}

Failures are analysed at trial level. Each of the 80 trials that entered repair is assigned to the skill matched to its first TLC diagnostic and scored after its single repair attempt (Table~\ref{tab:failure_skill_analysis}). Because every trial receives exactly one repair attempt, no per-attempt counts are reported; the diagnostics of the 12 failed repairs were classified, but no further repair followed.

\begin{table}[htbp]
\caption{Trial-level rescue by first matched skill (80 repair trials). EP: executable pass; PP: property pass (\texttt{TypeOK} and \texttt{DDMR26}).}
\label{tab:failure_skill_analysis}
\centering
\begin{tabular}{lrrr}
\toprule
Skill (first diagnostic) & Trials & EP & PP \\
\midrule
Unknown operator (\texttt{GENERIC\_FN}) & 45 & 40 & 34 \\
Missing next-state assignment & 27 & 27 & 21 \\
IF/THEN/ELSE parse error & 4 & 0 & 0 \\
Boolean evaluation & 3 & 0 & 0 \\
Incorrect function syntax & 1 & 1 & 1 \\
\midrule
Total & 80 & 68 & 56 \\
\bottomrule
\end{tabular}
\end{table}

\textbf{Repairability depends on failure class.}
Missing next-state assignments were rescued in all 27 trials under EP. The TLC diagnostic names the missing variables, which is consistent with the high rescue rate, but the experiment does not isolate why. Under PP only 21 of the 27 remain: six repaired modules complete their transitions yet violate \texttt{DDMR26}. Unknown-operator failures were rescued in 40 of 45 trials under EP and 34 of 45 under PP.
In contrast, IF/THEN/ELSE parse errors (0/4) and Boolean-evaluation errors (0/3) were never rescued by the single repair attempt. With $n\le 5$ per row, these are observations, not effect estimates, and the design cannot show whether a second attempt would help.

\textbf{EP gains are not property gains.}
Twelve of the 68 EP rescues violate \texttt{DDMR26} (six in each of the two largest classes). The verifier signal available to the loop contained no property check (Sec.~\ref{sec:gate}), so the loop could neither detect nor repair these violations. Enabling invariant checking would turn such violations into diagnostics, for which the registry already holds an invariant-violation skill; we leave this to future work.

\textbf{Skill registry.}
All 80 first diagnostics carry keys that exist in the final 17-skill registry; five distinct skills fired and twelve were never triggered, so this experiment provides no evidence about them. They were learned through previous runs over time. The registry persists across trials, approvals are not logged, and there is no control that repairs without skills. The results therefore show that diagnostic-conditioned regeneration with registry skills rescues many executability failures, but they do not attribute the rescues to the skills, and they do not evaluate skill synthesis or human approval.
\section{Limitations and Future Work}

This study is a controlled single-case pilot of verifier-guided repair, not a benchmark of TLA+ generation.

\textbf{Single requirement and model.}
The experiment uses one NASA DDMR-26 requirement and GPT-4o. The EP rates (20\%, 88\%) and PP rates (19\%, 75\%) characterize this requirement, model, prompt configuration and scaffold. Future work will extend the study across requirements, LLMs and domains.

\textbf{Engineered scaffold.}
The domain-engineered module scaffold reduces trivial structural failures, so the baseline rate is not a zero-shot estimate of GPT-4o's TLA+ capability.
The expert reference model was not provided to the LLM or used to build the scaffold; it served only as a reference artifact. Unscaffolded prompting was not evaluated, so the study does not quantify how much of the baseline is due to the scaffold.

\textbf{Verification gate and criteria.}
EP did not check \texttt{TypeOK} or \texttt{DDMR26} in 87 of 88 passing runs (Sec.~\ref{sec:gate}); PP re-scores saved modules but did not guide the loop, and a PP violation may stem from the specification or from the LLM-generated invariant. Neither criterion establishes semantic equivalence with the natural-language requirement, and no systematic fidelity assessment was performed. Reachable state spaces are small (8 distinct states in 84 of 88 passing modules), so exhaustive exploration covers little behavior.

\textbf{One repair attempt.}
Each failing trial received a single repair attempt; future study could check whether further attempts would rescue the remaining 12 trials.

\textbf{Registry, order dependence and missing control.}
The skill registry persists across trials, so trials are order-dependent and not independent.
Approved skills enter the registry on approval, whether or not the repair succeeds. Approval decisions were not recorded, all first diagnostics matched existing skills, and there is no no-skill control (re-prompting with the TLC output only, or resampling; the baseline EP rate of 20\% suggests resampling alone would rescue some failures). Rescues therefore cannot be attributed to skills, and skill synthesis and human approval are not evaluated. Future work will freeze or reset the registry, log approvals, and ablate skills.

\textbf{Bounded concurrency.}
The experiment models $K=3$ CLA instances; it does not establish behavior for larger bounds.

\textbf{Architectural preservation.}
Initially passing specifications bypass repair, so repair cannot introduce a regression; this is a property of the control flow, not an empirical claim about repair quality.

\textbf{Recording gaps.}
TLC logs of passing attempts and timing of successful repair attempts were not recorded, so latency is not reported and passes were audited by re-running TLC.

\section{Conclusion}

This pilot study asked whether executable verifier feedback improves the repairability of LLM-generated TLA+ specifications. In 100 strictly paired trials on NASA DDMR-26, 20 initial specifications passed TLC (EP) and 88 did after a single conditional repair attempt, rescuing 68 of 80 failing trials (85.0\%). The pipeline's generated TLC configurations omitted the encoded invariants in 87 of the 88 passing runs; re-verifying the saved modules against \texttt{TypeOK} and \texttt{DDMR26} gives 19 initial and 75 final passes (PP), i.e.\ 56 of 80 rescued (70.0\%). Because repair is entered only after an EP failure, initially passing specifications are structurally preserved.

Repairability is not uniform. Missing next-state assignments (27/27 EP; 21/27 PP) and unknown-operator failures (40/45 EP; 34/45 PP) were frequently rescued, whereas IF/THEN/ELSE parse errors (0/4) and Boolean-evaluation errors (0/3) were not; twelve EP rescues violate \texttt{DDMR26}, which the loop could not observe. The audit that exposed the dropped invariants is itself a lesson: a verification gate that silently omits properties can inflate success rates, and re-verifying saved artifacts is cheap.

The findings are limited to one requirement, one LLM, one repair attempt, small state spaces, and a persistent order-dependent skill registry without a no-skill control. They do not attribute the rescues to skills and do not evaluate skill synthesis or human approval. Future work should enable invariant checking inside the loop, add a no-skill control and a frozen-registry ablation, log approvals, and extend the evaluation across requirements and LLMs.

\section*{Acknowledgment}
The author acknowledges prior thesis work on LLM-based TLA+ generation in a
mechatronic context, from which a domain-expert-designed and TLA+-expert-
curated CLA reference model is reused here as a reference artifact.
\bibliographystyle{IEEEtran}
\bibliography{reference}

\begin{thebibliography}{10}
\providecommand{\url}[1]{#1}
\csname url@samestyle\endcsname
\providecommand{\newblock}{\relax}
\providecommand{\bibinfo}[2]{#2}
\providecommand{\BIBentrySTDinterwordspacing}{\spaceskip=0pt\relax}
\providecommand{\BIBentryALTinterwordstretchfactor}{4}
\providecommand{\BIBentryALTinterwordspacing}{\spaceskip=\fontdimen2\font plus
\BIBentryALTinterwordstretchfactor\fontdimen3\font minus
  \fontdimen4\font\relax}
\providecommand{\BIBforeignlanguage}[2]{{%
\expandafter\ifx\csname l@#1\endcsname\relax
\typeout{** WARNING: IEEEtran.bst: No hyphenation pattern has been}%
\typeout{** loaded for the language `#1'. Using the pattern for}%
\typeout{** the default language instead.}%
\else
\language=\csname l@#1\endcsname
\fi
#2}}
\providecommand{\BIBdecl}{\relax}
\BIBdecl

\bibitem{Newcombe2015}
C.~Newcombe, T.~Rath, F.~Zhang, B.~Munteanu, M.~Brooker, and M.~Deardeuff,
  ``How amazon web services uses formal methods,'' \emph{Communications of the
  ACM}, vol.~58, no.~4, pp. 66--73, 2015.

\bibitem{Dick2018CaptureLatch}
\BIBentryALTinterwordspacing
B.~N. Dick, N.~Mauch, and T.~W. Rupp, ``Capture latch assembly for the {NASA}
  docking system,'' in \emph{Proceedings of the 44th Aerospace Mechanisms
  Symposium}.\hskip 1em plus 0.5em minus 0.4em\relax Cleveland, Ohio, USA: NASA
  Glenn Research Center, May 2018, nASA/CP--2018-219887. [Online]. Available:
  \url{https://ntrs.nasa.gov/citations/20180004168}
\BIBentrySTDinterwordspacing

\bibitem{S095058492600218120261001}
\BIBentryALTinterwordspacing
Z.~Miao, J.~Shi, Y.~Huang, and X.~Guo, ``Nl2smt — a llm based smt-lib
  generation framework,'' \emph{Information and Software Technology}, vol. 198,
  no. null, pp. null--null, 2026, cluster: Residual Theme. [Online]. Available:
  \url{https://doi.org/10.1016/j.infsof.2026.108229}
\BIBentrySTDinterwordspacing

\bibitem{S016412122600174320261001}
\BIBentryALTinterwordspacing
R.~Zrelli, H.~A. Misson, M.~B. Attia, F.~G. de~Magalhaes, A.~Shabah, and
  G.~Nicolescu, ``Automatic translation of natural language requirements into
  ctl specifications using large language models: A multi-approach
  evaluation,'' \emph{The Journal of Systems \& Software}, vol. 240, no. null,
  pp. null--null, 2026, cluster: Residual Theme. [Online]. Available:
  \url{https://doi.org/10.1016/j.jss.2026.112941}
\BIBentrySTDinterwordspacing

\bibitem{S095070512502211720260228}
\BIBentryALTinterwordspacing
W.~Su, X.~Wu, and Y.~Zhao, ``Nl2acsl : Interactively translating natural
  language to ansi c specification language with large language models,''
  \emph{Knowledge-Based Systems}, vol. 335, no. null, pp. null--null, 2026,
  cluster: Theme 2: Formal Specification. [Online]. Available:
  \url{https://doi.org/10.1016/j.knosys.2025.115177}
\BIBentrySTDinterwordspacing

\bibitem{S095058492600047920260501}
\BIBentryALTinterwordspacing
S.~Hao, X.~Shi, H.~Liu, Y.~Yin, and X.~Chen, ``Template-guided interpretable
  reasoning with execution feedback for llm-based program repair,''
  \emph{Information and Software Technology}, vol. 193, no. null, pp.
  null--null, 2026, cluster: Residual Theme. [Online]. Available:
  \url{https://doi.org/10.1016/j.infsof.2026.108058}
\BIBentrySTDinterwordspacing

\bibitem{edscma_379826820260410}
\BIBentryALTinterwordspacing
Z.~Wang, T.~Lin, M.~Chen, H.~Li, M.~Yang, X.~Yi, S.~Qin, Y.~Luo, X.~Li, B.~Gu,
  L.~Lu, and J.~Yin, ``A tale of 1001 loc: Potential runtime error-guided
  specification synthesis for verifying large-scale programs,'' ebsco, 2026,
  cluster: Theme 2: Formal Specification. [Online]. Available:
  \url{https://doi.org/10.1145/3798268}
\BIBentrySTDinterwordspacing

\bibitem{edseee_1108172720250428}
\BIBentryALTinterwordspacing
N.~Tihanyi, Y.~Charalambous, R.~Jain, M.~A. Ferrag, and L.~C. Cordeiro, ``A new
  era in software security: Towards self-healing software via large language
  models and formal verification,'' ebsco, 2025, cluster: Theme 2: Formal
  Specification. [Online]. Available:
  \url{https://doi.org/10.1109/ast66626.2025.00020}
\BIBentrySTDinterwordspacing

\bibitem{S016764232500027920250901}
\BIBentryALTinterwordspacing
Z.~Chen, Y.~Deng, and W.~Du, ``Trusta: Reasoning about assurance cases with
  formal methods and large language models,'' \emph{Science of Computer
  Programming}, vol. 244, no. null, pp. null--null, 2025, cluster: Theme 2:
  Formal Specification. [Online]. Available:
  \url{https://doi.org/10.2139/ssrn.4956833}
\BIBentrySTDinterwordspacing

\bibitem{18247553520250115}
\BIBentryALTinterwordspacing
S.~Batsakis, I.~Tachmazidis, M.~Mantle, N.~Papadakis, and G.~Antoniou, ``Model
  checking using large language models—evaluation and future directions.''
  \emph{Electronics (2079-9292)}, vol.~14, no.~2, pp. 401--null, 2025, cluster:
  Theme 2: Formal Specification. [Online]. Available:
  \url{https://doi.org/10.3390/electronics14020401}
\BIBentrySTDinterwordspacing

\bibitem{LeCong2025ProgramSemantics}
\BIBentryALTinterwordspacing
T.~Le-Cong, B.~Le, and T.~Murray, ``Can llms reason about program semantics? a
  comprehensive evaluation of llms on formal specification inference,''
  \emph{arXiv preprint arXiv:2503.04779}, 2025, cluster: Theme 2: Formal
  Specification. [Online]. Available:
  \url{https://doi.org/10.18653/v1/2025.acl-long.1068}
\BIBentrySTDinterwordspacing

\bibitem{Yang2024SWEagent}
J.~Yang, C.~E. Jimenez, A.~Wettig, K.~Lieret, S.~Yao, K.~Narasimhan, and
  O.~Press, ``{SWE-agent}: Agent-computer interfaces enable automated software
  engineering,'' in \emph{Advances in Neural Information Processing Systems
  (NeurIPS)}, 2024, arXiv:2405.15793.

\bibitem{Wang2025OpenHands}
X.~Wang, B.~Li, Y.~Song, F.~F. Xu \emph{et~al.}, ``{OpenHands}: An open
  platform for {AI} software developers as generalist agents,'' in
  \emph{International Conference on Learning Representations (ICLR)}, 2025,
  arXiv:2407.16741.

\bibitem{Madaan2023SelfRefine}
A.~Madaan, N.~Tandon, P.~Gupta \emph{et~al.}, ``Self-refine: Iterative
  refinement with self-feedback,'' in \emph{Advances in Neural Information
  Processing Systems (NeurIPS)}, 2023, arXiv:2303.17651.

\bibitem{Shinn2023Reflexion}
N.~Shinn, F.~Cassano \emph{et~al.}, ``Reflexion: Language agents with verbal
  reinforcement learning,'' in \emph{Advances in Neural Information Processing
  Systems (NeurIPS)}, 2023, arXiv:2303.11366.

\bibitem{4118082120251017}
\BIBentryALTinterwordspacing
K.~Mao, B.~Hu, R.~Lin, Z.~Li, G.~Lu, and Z.~Zhang, ``Blueprint2code: a
  multi-agent pipeline for reliable code generation via blueprint planning and
  repair.'' \emph{Frontiers in artificial intelligence}, vol.~8, no. null, pp.
  1\,660\,912--null, 2025, cluster: Residual Theme. [Online]. Available:
  \url{https://doi.org/10.3389/frai.2025.1660912}
\BIBentrySTDinterwordspacing

\bibitem{edscma_3719351}
\BIBentryALTinterwordspacing
A.~Grishina, V.~Liventsev, A.~Härmä, and L.~Moonen, ``Fully autonomous
  programming using iterative multi-agent debugging with large language
  models,'' ebsco, null, cluster: Residual Theme. [Online]. Available:
  \url{https://doi.org/10.1145/3719351}
\BIBentrySTDinterwordspacing

\bibitem{lu2026smartnets}
T.~Lu, ``Neural-symbolic verification of blockchain-enabled iot systems via
  refinement mapping in tla+,'' in \emph{2026 International Conference on Smart
  Applications, Communications and Networking (SmartNets)}, 2026, pp. 1--4.

\bibitem{Bisharat2026LLMTLA}
A.~Bisharat, B.~Ortiz, E.~Spencer, K.~Bhadauria, T.~Wang, G.~K. Thiruvathukal,
  K.~L{\"a}ufer, and M.~Abuhamad, ``Can llms write correct tla+
  specifications?: Evaluating natural-language-to-tla+ generation,'' in
  \emph{Proceedings of the 21st International Conference on Software
  Technologies (ICSOFT 2026)}, 2026.

\bibitem{Bisharat2026TLABench}
A.~Bisharat, E.~Spencer, B.~Ortiz, K.~Bhadauria, M.~Nazari, B.~Santos,
  A.~Ramos, T.~Wang, G.~K. Thiruvathukal, K.~L{\"a}ufer, and M.~Abuhamad,
  ``Tla+-bench: An execution-grounded benchmark and dataset for
  natural-language to tla+ specification generation,'' \emph{arXiv preprint
  arXiv:2607.23425}, 2026.

\bibitem{Spencer2026TLAProver}
E.~Spencer, A.~Bisharat, B.~Ortiz, K.~Bhadauria, T.~Wang, G.~K. Thiruvathukal,
  K.~L{\"a}ufer, and M.~Abuhamad, ``Tla-prover: Verifiable tla+ specification
  synthesis via preference-optimized low-rank adaptation,'' in
  \emph{Proceedings of the 21st International Conference on Software
  Technologies (ICSOFT 2026)}, 2026, pp. 627--636.

\bibitem{cheng2026specula}
\BIBentryALTinterwordspacing
Q.~Cheng, S.~M.~R. Pial, R.~Tang, Y.~Su, E.~Ma, F.~Hackett, I.~Beschastnikh,
  Y.~Huang, and T.~Xu, ``Specula: Scaling formal specifications for autonomous
  model checking of system code,'' arXiv, July 2026. [Online]. Available:
  \url{https://www.microsoft.com/en-us/research/publication/specula-scaling-formal-specifications-for-autonomous-model-checking-of-system-code/}
\BIBentrySTDinterwordspacing

\bibitem{Lundberg2017SHAP}
S.~M. Lundberg and S.-I. Lee, ``A unified approach to interpreting model
  predictions,'' in \emph{Advances in Neural Information Processing Systems},
  vol.~30, 2017, pp. 4765--4774.

\bibitem{Ribeiro2016LIME}
M.~T. Ribeiro, S.~Singh, and C.~Guestrin, ``{``Why Should I Trust You?'':
  Explaining the Predictions of Any Classifier},'' in \emph{Proceedings of the
  22nd ACM SIGKDD International Conference on Knowledge Discovery and Data
  Mining}, 2016, pp. 1135--1144.

\bibitem{Hogan2021KnowledgeGraphs}
A.~Hogan, E.~Blomqvist, M.~Cochez, C.~d'Amato, G.~de~Melo, C.~Gutierrez,
  S.~Kirrane, J.~E. Labra~Gayo, R.~Navigli, S.~Neumaier, A.-C. Ngonga~Ngomo,
  A.~Polleres, S.~M. Rashid, A.~Rula, L.~Schmelzeisen, J.~Sequeda, S.~Staab,
  and A.~Zimmermann, \emph{Knowledge Graphs}.\hskip 1em plus 0.5em minus
  0.4em\relax Morgan \& Claypool Publishers, 2021.

\bibitem{Zhou2022NeuroSymbolic}
L.~Zhou, ``Neuro-symbolic approaches in artificial intelligence,''
  \emph{National Science Review}, vol.~9, no.~6, p. nwac035, 2022.

\end{thebibliography}

\end{document}